# Persistence-based early-warning indicators underestimate subpolar North Atlantic stability

Peng Gu[1,*] and Víctor Elvira[1]

1. School of Mathematics, The University of Edinburgh, Edinburgh, United Kingdom

*: Corresponding author: Peng Gu, pgu@ed.ac.uk

# Abstract

North Atlantic stability is often assessed using restoring rates inferred from sea surface temperature (SST) persistence, with increasing persistence interpreted as slower recovery from perturbations. We show theoretically that temporally correlated oceanic forcing and temporal binning can bias restoring rates inferred from SST persistence. To improve restoring-rate estimation, we introduce an SST–heat-flux restoring estimator (SHR) based on the lagged SST response to atmospheric forcing. In stochastic models, SHR recovers prescribed rates, whereas autocorrelation-based and recently proposed alternatives remain biased under combined atmospheric and oceanic forcing. Across climate models and observations, autocorrelation-based estimates are systematically lower than SHR estimates, highlighting the influence of oceanic forcing on persistence. Ocean heat-budget analysis in CESM2 reveals that oceanic processes dominate the restoring rate, with unresolved terms contributing more than resolved advection. SHR-based extrapolation suggests later tipping times, although these estimates remain highly uncertain.

## Introduction

The subpolar North Atlantic influences regional and basin-scale climate through deep-water formation, ocean heat transport and air–sea heat exchange.[1,2] Continued warming may weaken the Atlantic Meridional Overturning Circulation (AMOC)[3] and the subpolar gyre (SPG) circulation,[4] and nonlinear responses raise the possibility of abrupt change once critical thresholds are crossed.[5–8] Such changes could affect European climate, North Atlantic sea level, marine ecosystems and tropical rainfall.[1,9–11] These far-reaching consequences have motivated efforts to identify early-warning signals (EWS) of declining AMOC and SPG stability in long observational records, particularly of sea surface temperature (SST), which is used as a fingerprint of AMOC and SPG strength.[6,7,12–14]

Many EWS are based on critical slowing down (CSD), in which a system recovers increasingly slowly from small perturbations as it approaches a critical transition.[15–18] This slowing is quantified by the restoring rate $\lambda$, also termed the recovery rate, which measures how quickly perturbations decay back to equilibrium and approaches zero at the transition.[6,17,19] The restoring rate is therefore a direct measure of local stability. Because $\lambda$ cannot be observed directly, it is usually inferred statistically from properties of a time series such as persistence, that is, how long anomalies remain correlated with their past values. Persistence is typically measured by lag-one autocorrelation (AC1), a conventional indicator of CSD.[16–18] For a system driven by temporally uncorrelated (white-noise) forcing, persistence depends only on the restoring rate, so $\lambda$ can be estimated directly from AC1 (hereafter AC1-restoring).[17,20,21] This white-noise assumption is physically justified by classical stochastic climate theory, in which atmospheric weather fluctuations vary much faster than climate anomalies.[22,23]

In the subpolar North Atlantic, however, SST is driven by mixed forcing that combines atmospheric forcing with temporally correlated oceanic forcing, approximated as red noise (hereafter red oceanic forcing).[24,25] Atmospheric forcing varies rapidly, whereas oceanic forcing varies slowly and can sustain SST anomalies for longer than the restoring rate alone would allow.[26] For example, deep winter mixing in this region is both driven by strong surface heat loss and modulates the surface heat flux by entraining subsurface water, and it can prolong SST anomalies through their re-emergence in successive winters.[27,28] SST persistence may therefore reflect both the restoring rate and the timescale of the red oceanic forcing.[29] Temporal binning, such as monthly or annual averaging, reduces sampling uncertainty[20] but can further increase SST persistence by smoothing high-frequency variability.[30] Data gaps, outliers and changes in observing instruments can likewise bias persistence-based estimates.[31,32] Because EWS rely on how an estimate changes over time, these effects could bias the trend of AC1-restoring as well as its absolute value.[33]

Several recent methods estimate the restoring rate while accounting for temporally correlated forcing, including regression-based,[6,34] ratio-of-spectra (ROSA),[35] and autocorrelation- and spectrum-fitting[19] approaches. However, these methods are statistically motivated and treat the forcing either as a single noise process[6,19] or as known.[35] They do not explicitly represent the physical forcing structure of subpolar North Atlantic SST, which combines atmospheric and oceanic forcing that are not directly observed.[24,25,36] It therefore remains unclear how reliably conventional AC1-restoring and these recent methods estimate the SST restoring rate under mixed forcing and temporal binning.

Here we first quantify how, under mixed forcing and temporal binning, both AC1-restoring and these recent methods underestimate the SST restoring rate and can show spurious declines. To overcome this bias, we introduce a physically motivated SST–heat-flux restoring estimator (SHR), which estimates the restoring rate from the lagged covariance between SST and atmospheric forcing reconstructed from surface heat flux, and therefore does not require the oceanic forcing to be known. In a linear stochastic climate model and an idealized tipping experiment, SHR recovers prescribed restoring rates and distinguishes CSD from changes in forcing statistics, whereas AC1-restoring and these recent methods remain biased. Applied to CMIP6 simulations and observations, SHR yields systematically higher restoring rates than AC1-restoring and shows that subpolar SST restoring arises more from ocean processes than from air–sea heat exchange. A heat-budget decomposition in CESM2 further attributes this oceanic restoring mainly to residual processes, which include parameterized vertical mixing and entrainment, rather than to resolved advection. In observations, SHR implies a later tipping time than AC1-restoring, although such extrapolations remain highly uncertain. SST persistence alone therefore cannot be interpreted as a direct measure of subpolar North Atlantic stability.

## Results

## Red oceanic forcing and temporal binning inflate SST persistence

We first revisit the conditions under which SST persistence uniquely determines the restoring rate. In the classical linear stochastic climate model,[23] the SST anomaly $T$ evolves as

$$\frac{dT}{dt} = -\lambda T + F_a(t) \tag{1}$$

where $\lambda > 0$ is the restoring rate and $F_a(t)$ is the rapidly varying atmospheric forcing, approximated as white noise. Under this white-noise forcing, SST autocorrelation decays exponentially. At the lag-one interval $\Delta t_1$,

$$AC1 = e^{-\lambda \Delta t_1} \tag{2}$$

and AC1-restoring is

$$\lambda_{AC1} = -\frac{\ln(AC1)}{\Delta t_1} \tag{3}$$

A higher AC1 therefore corresponds to a lower AC1-restoring estimate and a longer restoring timescale ($1/\lambda$), provided that the forcing remains white and $\lambda$ is constant over the estimation window.

For subpolar North Atlantic SST, this one-to-one mapping can be altered by slowly varying oceanic forcing and temporal binning. To isolate their effects, we use a hierarchy of four stochastic experiments (Methods): a white-noise benchmark following Eq. 1 (WHITE), the benchmark with temporal binning, in which SST is averaged over windows of length $L$ (BIN), the benchmark with added oceanic forcing $F_o(t)$, approximated as red noise with decorrelation timescale $1/a$ (MIXED), and the benchmark with both (MIXED+BIN). All four experiments use the same restoring rate, $\lambda = 0.5$ $\text{month}^{-1}$ (a 2-month restoring timescale), so any deviation of AC1-restoring from this prescribed value arises from oceanic forcing, temporal binning or their combination.

Both effects inflate SST persistence and lower AC1-restoring relative to the white-noise benchmark (Fig. 1a). In WHITE, AC1 at a one-month lag is about 0.60, consistent with Eq. 2. Monthly binning (BIN) raises AC1 to about 0.73 and reduces AC1-restoring to 64% of the prescribed rate. Oceanic forcing with a timescale of 8 months (MIXED), longer than the 2-month restoring timescale, raises AC1 to about 0.78 and reduces AC1-restoring to about 50%. With both effects (MIXED+BIN), AC1 rises to about 0.85 and AC1-restoring falls to 32%. The underestimation grows as the binning window lengthens (Fig. 1b) and as the oceanic forcing timescale increases (Fig. 1c), and is greatest when the two effects act together (Fig. 1d). Physically, because adjacent bins contain temporally proximate values, consecutive bin means are more strongly correlated than unbinned SST at the same lag, causing AC1-restoring to underestimate $\lambda$ even for short binning windows. Oceanic forcing introduces an additional SST component that decays on the timescale $1/a$ rather than $1/\lambda$. When $1/a$ exceeds $1/\lambda$, this slower component dominates SST persistence, and AC1-restoring increasingly reflects the forcing timescale rather than the restoring rate.

SHR avoids this bias by estimating the restoring rate from the SST response to atmospheric forcing instead of from SST persistence (see Methods, “SST–heat-flux restoring estimator”). Because atmospheric forcing varies rapidly, the SST response to it decays at the restoring rate alone. In the linear model assumed here, SST is the sum of the responses to atmospheric and oceanic forcing. If the two forcings are independent, the response to oceanic forcing is uncorrelated with atmospheric forcing, regardless of its timescale or structure, and therefore does not contribute to their lagged covariance. SHR is thus unaffected by SST variability generated by any such oceanic forcing, as shown explicitly for red oceanic forcing in Eq. M10 (Methods). Binning scales the lagged covariance between atmospheric forcing and subsequent SST by a common factor at positive lags, $A(L)e^{-\lambda\tau}$ (Methods). Because SHR is derived from the ratio of covariances at two lags, $A(L)$ cancels, and the inferred restoring rate is independent of the binning window. In MIXED+BIN, SHR therefore remains close to the prescribed restoring rate, whereas AC1-restoring declines as the oceanic forcing timescale increases (Fig. 1d). However, SHR has larger estimation uncertainty than AC1-restoring, particularly for short records (Fig. 1d, Supplementary Fig. 1).

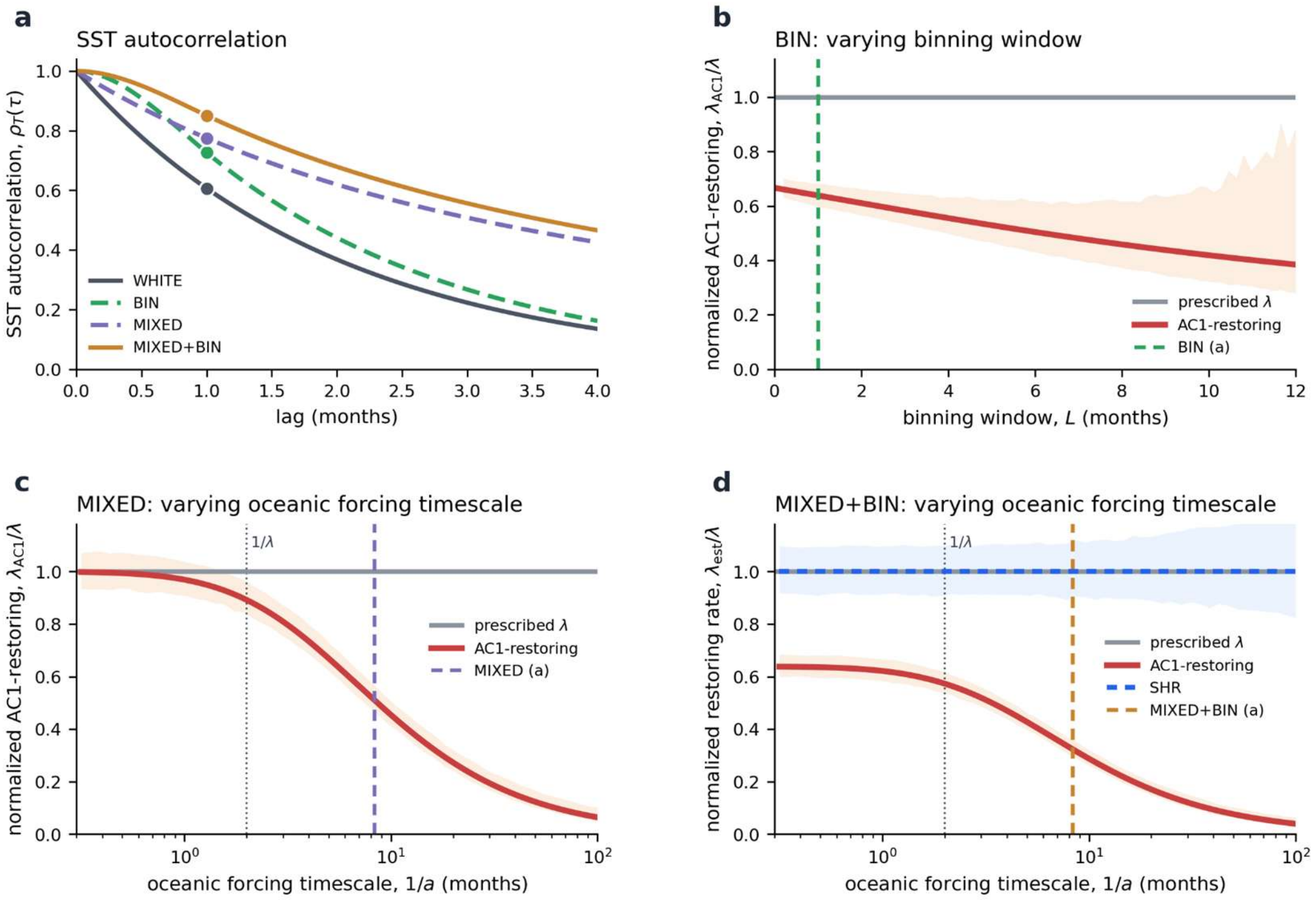

**Fig. 1 | SST persistence does not uniquely determine the restoring rate. a,** Analytic SST autocorrelation functions, $\rho_T(\tau)$, for the white-noise benchmark (WHITE) and for experiments adding one-month temporal binning (BIN), oceanic forcing with a timescale of about 8 months (MIXED), or both (MIXED+BIN). All experiments use the same prescribed restoring rate, $\lambda = 0.5$ month$^{-1}$. Colored circles mark AC1 at a one-month lag. **b,** AC1-restoring normalized by the prescribed restoring rate ($\boldsymbol{\lambda_{AC1}/\lambda}$) in BIN as a function of the binning window $L$, without oceanic forcing. **c,** As in b, but in MIXED as a function of the oceanic forcing timescale $1/a$, without temporal binning. **d,** Normalized restoring estimated by AC1-restoring and SHR in MIXED+BIN as a function of the oceanic forcing timescale with one-month temporal binning. In **b–d**, grey horizontal lines mark the prescribed restoring rate, red curves show the analytic AC1-restoring solutions and orange shading denotes the 10th–90th percentile range across 1,000 Monte Carlo realizations. In **d**, the blue dashed line and blue shading show the analytic SHR solution and corresponding 10th–90th percentile range. Colored vertical dashed lines in **b–d** mark the cases shown in **a**, and dotted vertical lines in **c** and **d** represent the restoring timescale, $1/\lambda = 2$ months.

## Recent methods assume fast correlated forcing or known total forcing

We next compare SHR with four recent methods that also account for temporally correlated forcing.[6,19,35] These methods are derived from generic stochastic models of a noise-driven system rather than from the physics of a specific climate system. They fall into two groups: methods that use only the observed time series, and methods that also require the forcing time series. The first group comprises the regression-based method (GLS)[6] and the autocorrelation-fitting (ACS) and spectrum-fitting methods (PSD),[19] which assume that the system is driven by a single red-noise process. In this model, the time series depends on two rates, the restoring rate $\lambda$ and the forcing decorrelation rate $a$, and its autocorrelation and spectrum are invariant under interchange of the two (Methods). Both rates can therefore be estimated, but the time series alone cannot determine which corresponds to restoring. ACS and PSD resolve this ambiguity by assigning the smaller rate to restoring, which assumes that the forcing decorrelates faster than the system recovers,[19] and the iterative GLS regression converges to the same solution. Under red-noise forcing alone, all three methods improve substantially on AC1-restoring, recovering $\lambda$ when forcing is faster than restoring, but underestimate $\lambda$ when forcing is slower. The ratio of estimated to prescribed restoring rate, $\lambda_{est}/\lambda$, then decreases to about 0.2 when the forcing timescale is five times the restoring timescale (Fig. 2a). This assumption that forcing decorrelates faster than the system recovers is questionable in the subpolar North Atlantic, where oceanic forcing varies on interannual to decadal timescales[24–26,37] and may therefore vary more slowly than SST anomalies are damped.[30,38]

In our stochastic SST model under mixed forcing (white-noise atmospheric plus red-noise oceanic forcing), the single red-noise assumption no longer holds, and GLS, ACS and PSD underestimate $\lambda$ even when oceanic forcing is faster than restoring. When the two timescales are equal, they recover only 34–56% of $\lambda$ (Fig. 2b), compared with 88–91% under red-noise forcing (Fig. 2a). Across all oceanic forcing timescales, ACS and PSD reduce this bias relative to AC1-restoring, whereas GLS remains comparably or more strongly biased. SHR avoids these limitations by using a second observed time series, surface heat flux. From surface heat flux, SHR estimates the atmospheric forcing, which acts on SST as a sequence of short-lived, random impulses.[22,23] Once an impulse has passed, the resulting SST anomaly decays at the restoring rate, whereas SST variability driven by oceanic forcing is independent of these impulses. SHR therefore isolates $\lambda$ from the oceanic forcing timescale and remains close to the prescribed value across all oceanic forcing timescales (Fig. 2b).

ROSA[35] belongs to the second group. It makes no assumption about the forcing structure, because it estimates the restoring rate from the ratio of the state spectrum to the forcing spectrum, and it recovers $\lambda$ when the total forcing is supplied (Supplementary Fig. 2). This advantage, however, requires the total forcing to be known, which can be challenging in practice. When the oceanic forcing is missing or underestimated, ROSA underestimates $\lambda$, and with atmospheric forcing alone $\lambda_{est}/\lambda$ decreases from about 0.7 to 0.2 as the oceanic forcing timescale increases (Supplementary Fig. 2). For observed SST, neither forcing is measured directly. Atmospheric forcing can be estimated from surface heat flux, whereas oceanic forcing is inferred indirectly, for example from heat-budget residuals, with large uncertainty.[36]

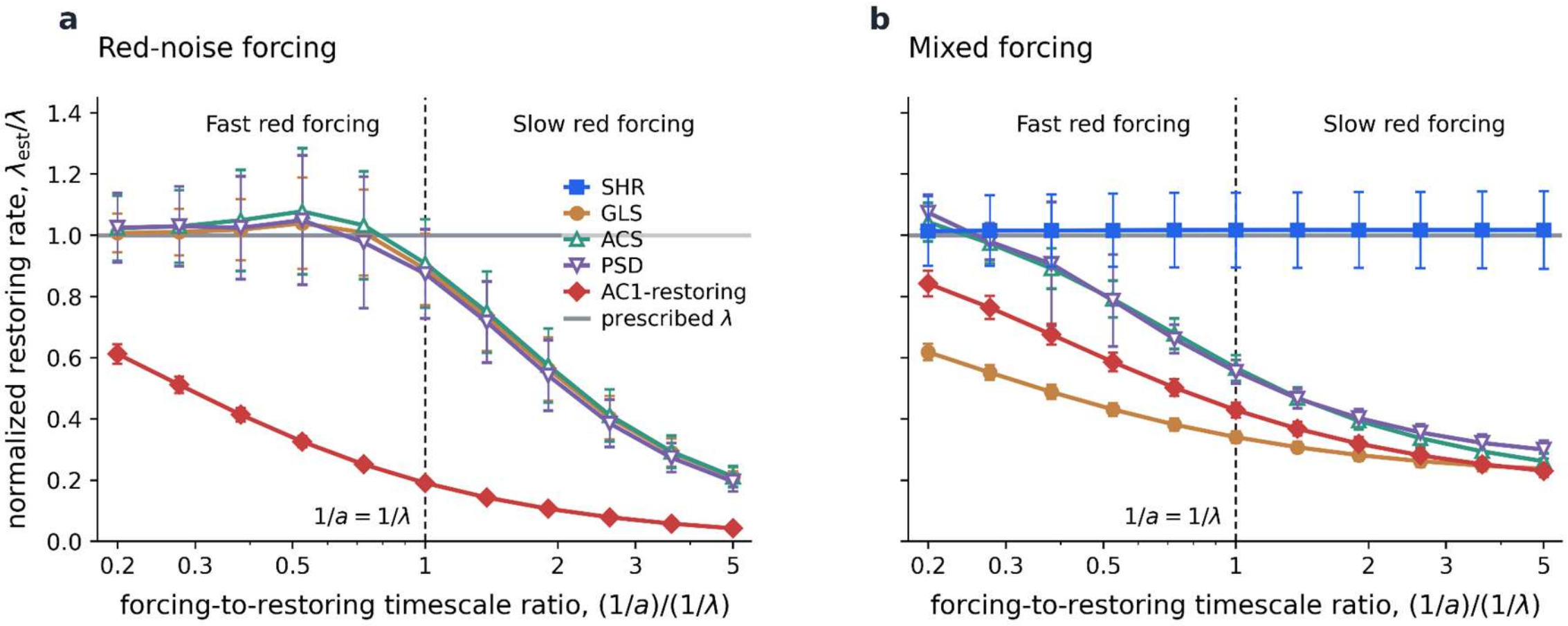

**Fig. 2 | Recent methods underestimate the restoring rate under slow or mixed forcing. a,b,** Normalized restoring estimates, $\lambda_{est}/\lambda$, as a function of the forcing-to-restoring timescale ratio, $(1/a)/(1/\lambda)$, under red-noise forcing alone **(a)** and mixed forcing, which is white-noise atmospheric plus red-noise oceanic forcing **(b)**. Estimates are shown for SHR, GLS, ACS, PSD and AC1-restoring. All experiments use a prescribed restoring rate of $\lambda = 0.5$ month$^{-1}$ and 200-year records. Symbols show the mean and error bars ±1 standard deviation across 1,000 Monte Carlo realizations. Grey horizontal lines represent the prescribed restoring rate, and dashed vertical lines indicate equal forcing and restoring timescales. SHR is not shown in **a** because it requires atmospheric forcing, which is absent under red-noise forcing alone.

## SHR recovers restoring-rate declines and avoids forcing-driven false alarms

Beyond the linear stochastic framework, a robust restoring diagnostic should detect genuine critical slowing down and distinguish it from changes in SST persistence caused by oceanic forcing or temporal binning. We therefore evaluated SHR and AC1-restoring, with the recent methods GLS, ACS and PSD, in a nonlinear model driven gradually towards a fold bifurcation (Fig. 3a; Methods). Because the model’s stable branch is known, its local restoring rate can be calculated directly from the linearized dynamics. We assessed whether each method detects a significant decline in the restoring rate and quantified the relative bias of its estimated trend (Methods).

Under white-noise forcing, both AC1-restoring and SHR detected a significant decline in $\lambda$ in almost all realizations, with small trend bias (3–4%; Fig. 3b,f). With temporal binning, mixed forcing or both, AC1-restoring still detected a significant decline in all realizations but substantially underestimated its magnitude (by 31–57%; Fig. 3g–i). This is because oceanic forcing timescale and temporal binning inflate SST persistence (Fig. 1), so AC1-restoring underestimates $\lambda$ in every window throughout the approach to tipping (Fig. 3c–e). Across windows, the AC1-restoring estimates follow the true $\lambda$ with slopes of only 0.4–0.7, compared with about 1 for SHR (Supplementary Fig. 3). The underestimate therefore narrows as $\lambda$ declines, and the estimated decline is only 40–70% of the true decline. By contrast, SHR not only detected a significant decline in nearly all realizations but also accurately estimated its magnitude (trend bias within 5%; Fig. 3f–i), although its spread across realizations was about twice that of AC1-restoring. Thus, AC1-restoring detects genuine critical slowing down but underestimates its rate, whereas SHR captures both its presence and its magnitude.

Unlike SHR, the recent methods remained substantially biased under temporal binning, oceanic forcing or both. Under binning alone, GLS was nearly unbiased (−4%), whereas ACS and PSD overestimated the trend (by 24–45%), and their large spread reduced their ability to detect a significant decline (only 69–77% of realizations; Fig. 3g). Under mixed forcing, GLS and ACS underestimated the trend almost as much as AC1-restoring (by about 25%, compared with 31%; Fig. 3h), consistent with their assumption of a single noise process (Fig. 2b). PSD captured this trend despite underestimating $\lambda$ itself, because its underestimate remained nearly constant across windows (Supplementary Fig. 3c). When both effects were combined, all three methods substantially underestimated the trend (by 37–49%; Fig. 3i). Despite these biases, all three still detected a significant decline in most realizations under mixed forcing (89–100%; Fig. 3h,i). Thus, like AC1-restoring, the recent methods mostly detect the decline but, unlike SHR, do not accurately estimate its magnitude.

Fixed-restoring experiments further tested whether changes in forcing alone could generate false early-warning signals (Supplementary Fig. 4). With the $\lambda$ held constant, we separately weakened atmospheric forcing, strengthened the oceanic forcing and lengthened the oceanic forcing timescale. In all three experiments, AC1-restoring showed a significant decline in 25–94% of realizations despite constant restoring (Supplementary Fig. 4g–i). GLS, ACS and PSD reduced these false alarms but still produced them in 10–82% of realizations. By contrast, SHR produced false alarms in only about 4% of realizations, close to the 5% expected by chance, because neither changes in forcing amplitude nor oceanic forcing affect its covariance ratio. Thus, SHR responds to genuine critical slowing down but not to forcing-driven changes in SST persistence.

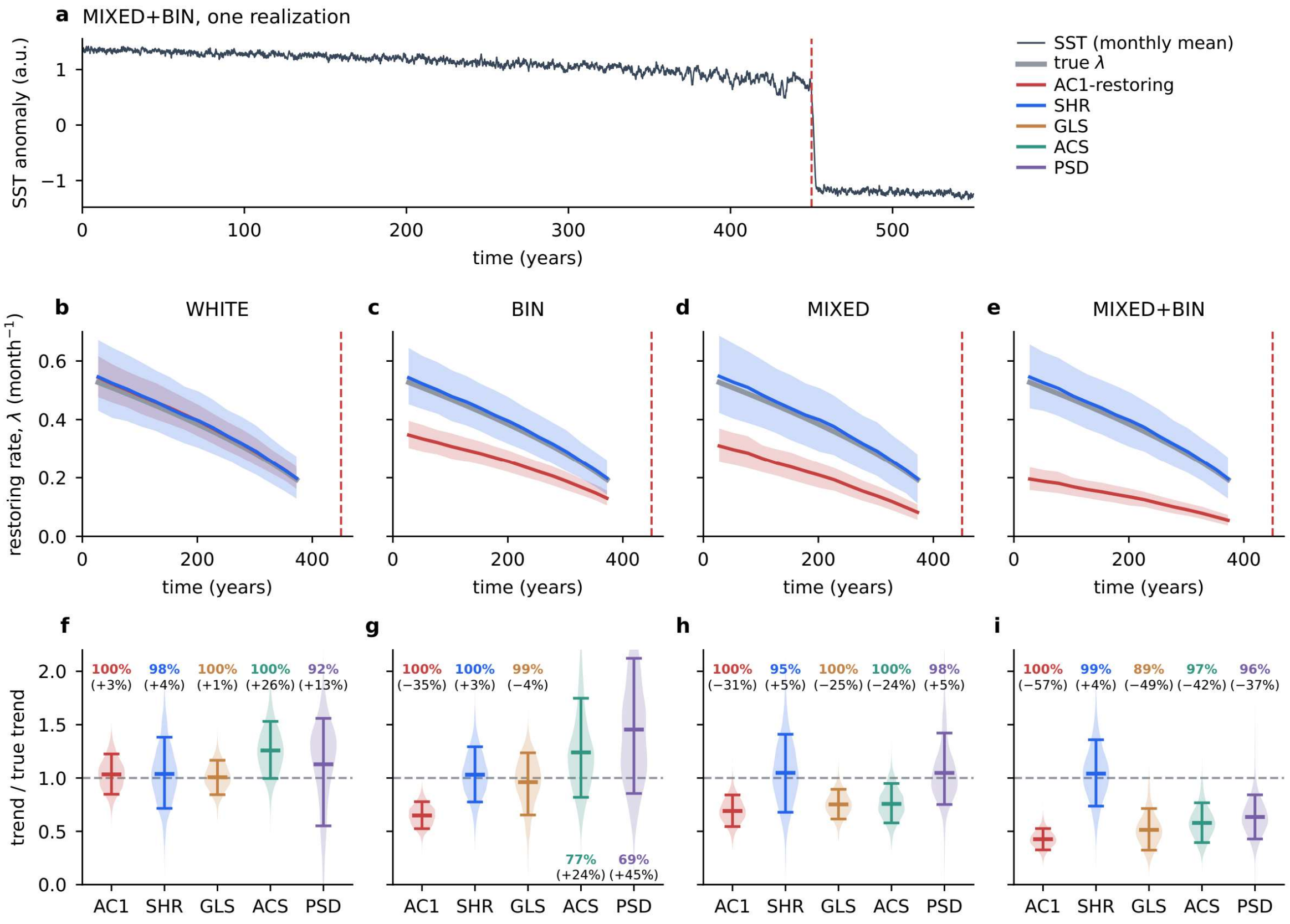

**Fig. 3 | SHR recovers the decline in restoring rate towards a fold under mixed forcing and temporal binning.** SST is simulated with a nonlinear fold model, $dT/dt = K[T - T^3 - r(t)] + F_a + F_o$, in which the control parameter $r(t)$ increases gradually towards a fold bifurcation at year 450 (dashed red lines). The stable branch $T_s$ satisfies $T_s - T_s^3 - r = 0$, which gives the true restoring rate $\lambda = K(3T_s^2 - 1)$. The oceanic forcing $F_o$ has a decorrelation timescale of $1/a = 10$ months. Simulations use $K = 0.12$ month$^{-1}$ and a time step of 0.05 months over 550 years. **a,** Monthly-mean SST from a single MIXED+BIN realization. **b–e,** True $\lambda$ (grey) and restoring rates estimated by AC1-restoring (red) and SHR (blue) in 50-year sliding windows between years 2.5 and 397.5 for WHITE **(b)**, BIN **(c)**, MIXED **(d)** and MIXED+BIN **(e)**. Lines denote the ensemble mean and shading the 10th–90th percentile range. **f–i,** Distributions of estimated restoring-rate trends normalized by the true trend (dashed line). Vertical bars denote the 10th–90th percentile range and horizontal bars represent the ensemble mean. Colored values give the detection rate and values in brackets give the bias of the mean normalized trend (Methods). Ensemble statistics in **b–i** are based on 1,000 Monte Carlo realizations for each case.

## Strong oceanic forcing biases AC1-restoring in CMIP6 and observations

The idealized experiments established how SHR and AC1-restoring should compare when SST persistence arises from different processes. When persistence is controlled primarily by intrinsic restoring under white-noise atmospheric forcing, the two estimates should be similar (Fig. 3b). When temporal binning and oceanic forcing contribute substantially to persistence, AC1-restoring should instead be lower than SHR because the AC1 misinterprets these additional sources of persistence as weaker restoring (Fig. 1d and Fig. 3c–e). We therefore compared SHR and AC1-restoring across CMIP6 historical simulations and observations (Fig. 4a). In CMIP6 historical simulations, the multi-model mean AC1-restoring was approximately 0.1 $\text{month}^{-1}$, only one-third of the mean SHR value of 0.3 $\text{month}^{-1}$. Observations show a consistent result, with AC1-restoring 40–50% lower than SHR across the observations.

Although AC1-restoring was consistently lower than SHR, the difference varied across models and observations (Fig. 4a). Because all estimates used the same monthly temporal binning, differences in binning window could not explain this variation. The stochastic benchmark instead predicted that AC1-restoring bias increased with both the oceanic forcing timescale and the magnitude of oceanic forcing relative to atmospheric heat-flux forcing, quantified by $\text{Var}(F_o)/\text{Var}(F_a)$ (Fig. 4b). The oceanic forcing timescale exceeded one month in 24 of 31 CMIP6 models and all observations, while oceanic forcing magnitude is greater than atmospheric forcing in all models and observations. Power spectra further show that the oceanic forcing was redder than atmospheric heat-flux forcing in 25 of 31 models (Supplementary Fig. 5), in line with previous evidence for substantial oceanic contributions to extratropical SST variability.[25,39] These results indicate that the lower AC1-restoring values in Fig. 4a are consistent with bias from comparatively strong oceanic forcing and therefore do not uniquely indicate weak intrinsic restoring.

To identify the physical contributions to SHR restoring rate, we decomposed $\lambda_{SHR}$ into local atmospheric heat-flux feedback ($\lambda_a$) and oceanic component ($\lambda_o$) (Fig. 4c). The oceanic component exceeded the atmospheric component in 28 of 31 CMIP6 models and all three observations, accounting for 83% of $\lambda_{SHR}$ in the multi-model mean and 83–95% across observations. This dominance indicates that SPG SST anomalies decay primarily through ocean dynamical and mixed-layer processes rather than local air–sea heat-flux damping. Such processes can involve changes in ocean heat-transport convergence, entrainment across the mixed-layer base, convection, vertical mixing and exchange with subsurface thermal anomalies.[38] Because $\lambda_o$ obtained as the difference $\lambda_{SHR} - \lambda_a$, Fig. 4c cannot determine which processes dominate. We therefore examine these processes using CESM2 heat-budget diagnostics in the next section.

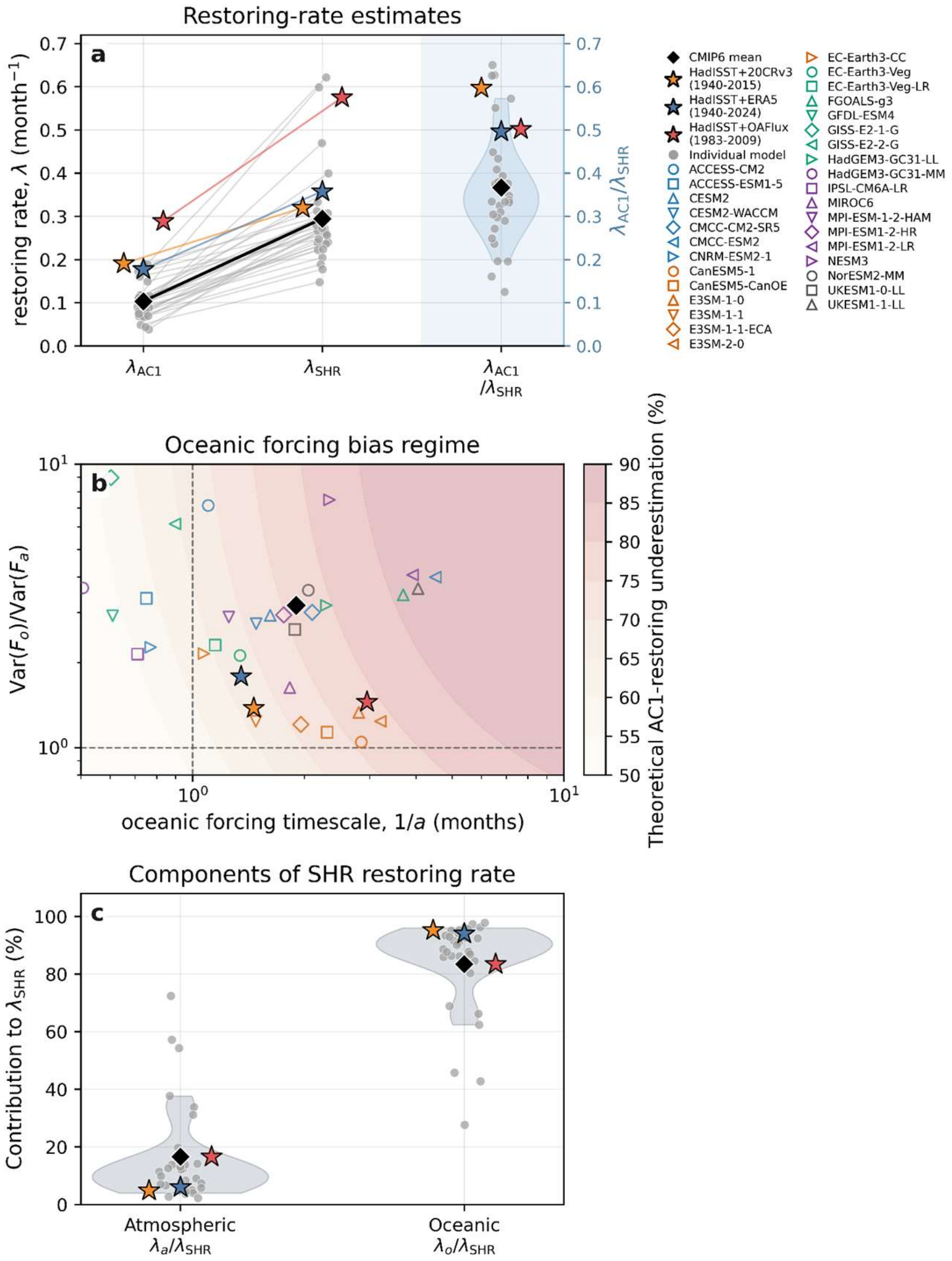

**Fig. 4 | AC1-restoring is systematically lower than SHR.** **a,** Paired AC1-restoring ($\lambda_{AC}$ ) and SHR ($\lambda_{SHR}$) estimates from 31 CMIP6 historical simulations and observations. The right-hand distribution shows $\lambda_{AC1}/\lambda_{SHR}$, with the violin representing the central 10th–90th percentile range across models. **b,** Oceanic forcing regimes defined by the oceanic forcing timescale, $1/a$ , and the forcing-variance ratio, $\text{Var}(F_o)/\text{Var}(F_a)$ . Open colored markers show individual models. Background shading shows the theoretical underestimation of restoring by AC1-restoring in the stochastic benchmark, evaluated at the multi-model mean $\lambda_{SHR}$. **c,** Partition of $\lambda_{SHR}$ into local atmospheric heat-flux and oceanic components, $\lambda_a/\lambda_{SHR}$ and $\lambda_o/\lambda_{SHR}$, respectively. Violin distributions represent the central 10th–90th percentile ranges across models, grey points show individual models, black diamonds show multi-model means and stars show observations. Across panels, individual models are shown by grey points and lines in **a** and **c** or open-colored symbols in **b**, while black diamonds and colored stars denote multi-model means and observations, respectively.

## Residual ocean processes dominate subpolar SST restoring in CESM2

To investigate the physical origin of the ocean-dominated restoring identified in Fig. 4c, we selected CESM2 as a case study. CESM2 provides the surface and ocean heat-budget diagnostics required for this decomposition and captures key feedbacks and stratification in the SPG.[40] We compared the subpolar and midlatitude North Atlantic as contrasting mixed-layer regimes. Midlatitude SST anomalies occur in shallower, more atmosphere-coupled mixed layers, whereas subpolar anomalies are embedded in deeper mixed layers shaped by convection and stratification changes. We therefore expected a larger atmospheric contribution to midlatitude restoring and a stronger oceanic contribution in the subpolar region. CESM2 showed this regional contrast (Fig. 5a). The total SHR restoring rate was approximately 0.30 month$^{-1}$ in the subpolar region and 0.53 month$^{-1}$ in the midlatitude region, but the weaker subpolar restoring was more strongly ocean-dominated. The oceanic component accounted for 95% of $\lambda_{SHR}$ in the subpolar region and 76% in the midlatitude region, while the atmospheric contribution increased from 5% to 24%.

The atmospheric decomposition showed why local air–sea heat-flux feedbacks accounted for only a small fraction of SPG restoring (Fig. 5b). Latent heat flux made the largest atmospheric contribution to SST recovery in both regions, consistent with evaporative heat loss reducing SST anomalies, but its contribution was smaller in the SPG. The shortwave heat-flux contribution opposed this restoring tendency, whereas longwave and sensible heat fluxes made smaller positive contributions. The deep SPG mixed layer also distributes a given surface heat-flux perturbation over a larger water volume, increasing thermal inertia and reducing the resulting SST tendency. Partial compensation among the heat-flux components, combined with this large thermal inertia, therefore limits the atmospheric contribution to subpolar SST recovery.

The oceanic decomposition showed that the dominant subpolar contribution did not arise from resolved advection (Fig. 5c). Resolved horizontal advection contributed -29% of $\lambda_o$, indicating that it opposed SST recovery, while vertical advection contributed only 3%. The residual term contributed 127% of $\lambda_o$, exceeding 100% because it compensated for the negative horizontal-advection contribution. At midlatitudes, the residual term also dominated (88%), whereas horizontal advection contributed positively (14%) and vertical advection remained negligible (-2%). The residual term is defined as the remaining ocean heat-budget tendency after resolved horizontal and vertical advection are removed. It may combine entrainment, mixing, convection, parameterized transport, numerical closure and omitted terms. In CESM2, as in most coarse-resolution models, deep convection and vertical mixing are parameterized rather than resolved. The residual term therefore likely includes substantial subgrid-scale vertical heat transport, and the small resolved vertical advection does not imply a minor role for vertical ocean processes. Entrainment and mixing can promote SST recovery by redistributing anomalous heat vertically over the deep winter mixed layer, whereas resolved horizontal advection acted to sustain surface anomalies in the SPG. The archived CESM2 diagnostics available for this offline analysis do not resolve all process-level tendencies needed to separate these mechanisms. Figure 5c therefore identifies the residual term as the dominant diagnosed contribution to subpolar restoring, while further attribution would require targeted online heat-budget diagnostics.

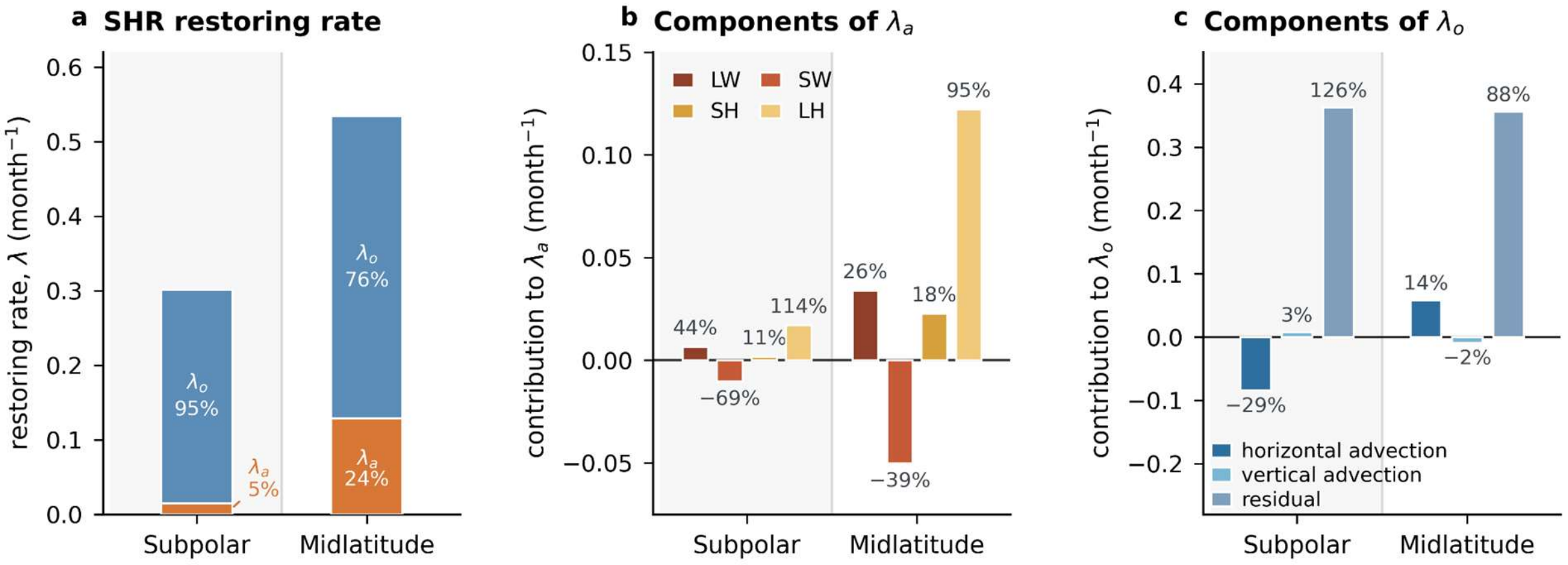

**Fig. 5 | Residual ocean processes dominate subpolar SST restoring in CESM2**. **a,** Total SHR restoring rate, $\lambda_{SHR} = \lambda_a + \lambda_o$, in the subpolar and midlatitude North Atlantic, decomposed into local atmospheric heat-flux and oceanic components. Percentages indicate the contributions of $\lambda_a$ and $\lambda_o$ to $\lambda_{SHR}$. **b,** Atmospheric component, $\lambda_a$, decomposed into contributions from longwave (LW), shortwave (SW), sensible-heat (SH) and latent-heat (LH) fluxes. **c,** Oceanic component, $\lambda_o$, decomposed into resolved horizontal advection, resolved vertical advection and the residual term. In **b** and **c,** bars show point estimates in month$^{-1}$, and labels give each term as a percentage of $\lambda_a$ or $\lambda_o$, respectively. Subcomponent estimates in **b** and **c** were rescaled so that their sums equal $\lambda_a$ and $\lambda_o$, respectively (Methods). The residual term denotes the remaining ocean heat-budget tendency after removing resolved horizontal and vertical advection.

## SHR implies later tipping than AC1-restoring in observations

Previous studies have estimated the timing of a potential AMOC transition from SST-based indicators, by fitting a fold model with maximum likelihood[7,13] or linearly extrapolating squared restoring-rate estimates to zero.[41,42] Such estimates are highly uncertain and depend on model assumptions, observations and preprocessing.[13,43] Rather than predicting an exact transition date, we therefore tested how the choice of estimator affects the implied tipping time. We applied all estimators to subpolar North Atlantic SST in 50-year moving windows, using 20CRv3 surface heat flux and four SST products (Fig. 6a). Because the squared restoring rate declines approximately linearly towards a tipping,[7,13,42] we took the zero crossing of a linear fit to $\lambda^2$ from 1950 as the implied tipping time.

Since the mid-twentieth century, SHR has been consistently higher than AC1-restoring across all SST products, reaching approximately 0.22–0.26 $month^{-1}$ in the final 1966–2015 window, compared with 0.12–0.17 $month^{-1}$ for AC1-restoring (Fig. 6a). This difference is expected, because comparatively strong oceanic forcing in the subpolar North Atlantic (Fig. 4b), with monthly binning, causes AC1-restoring to underestimate $\lambda$ (Figs. 1 and 3c–e). Because $\lambda^2$ declined at a similar rate for both estimators, SHR, which started from about twice the level of AC1-restoring in 1950, took about twice as long to reach zero, implying a tipping time about four decades later (2041 versus 1998; Fig. 6a). GLS, ACS and PSD, which also rely on SST alone and underestimate $\lambda$ under mixed forcing (Fig. 2b), gave similarly early crossings (1992–2008). Early tipping times inferred from SST persistence may therefore partly reflect an underestimated restoring rate rather than a faster loss of stability.

The implied tipping times were sensitive to the fitting choices (Fig. 6b,c). For trend-fit start years between 1940 and 1960, the crossings ranged from approximately 1994 to 2001 for AC1-restoring and from 2043 to 2092 for SHR. For window lengths between 30 and 55 years, they ranged from approximately 1993 to 2032 and from 2023 to 2086, respectively, with comparable values only for 40-year windows. GLS, ACS and PSD generally yielded crossings close to those of AC1-restoring. The quantitative timing is further limited by observational uncertainty. 20CRv3 is the only surface heat-flux product spanning most of the SST record, and observational coverage is sparser before 1950 (Supplementary Fig. 6), which motivated our choice to begin the fits in 1950. Because SHR is derived from surface heat flux, it is directly affected by these uncertainties. A precise tipping date therefore cannot be inferred, but SHR implied later tipping than AC1-restoring in nearly all configurations.

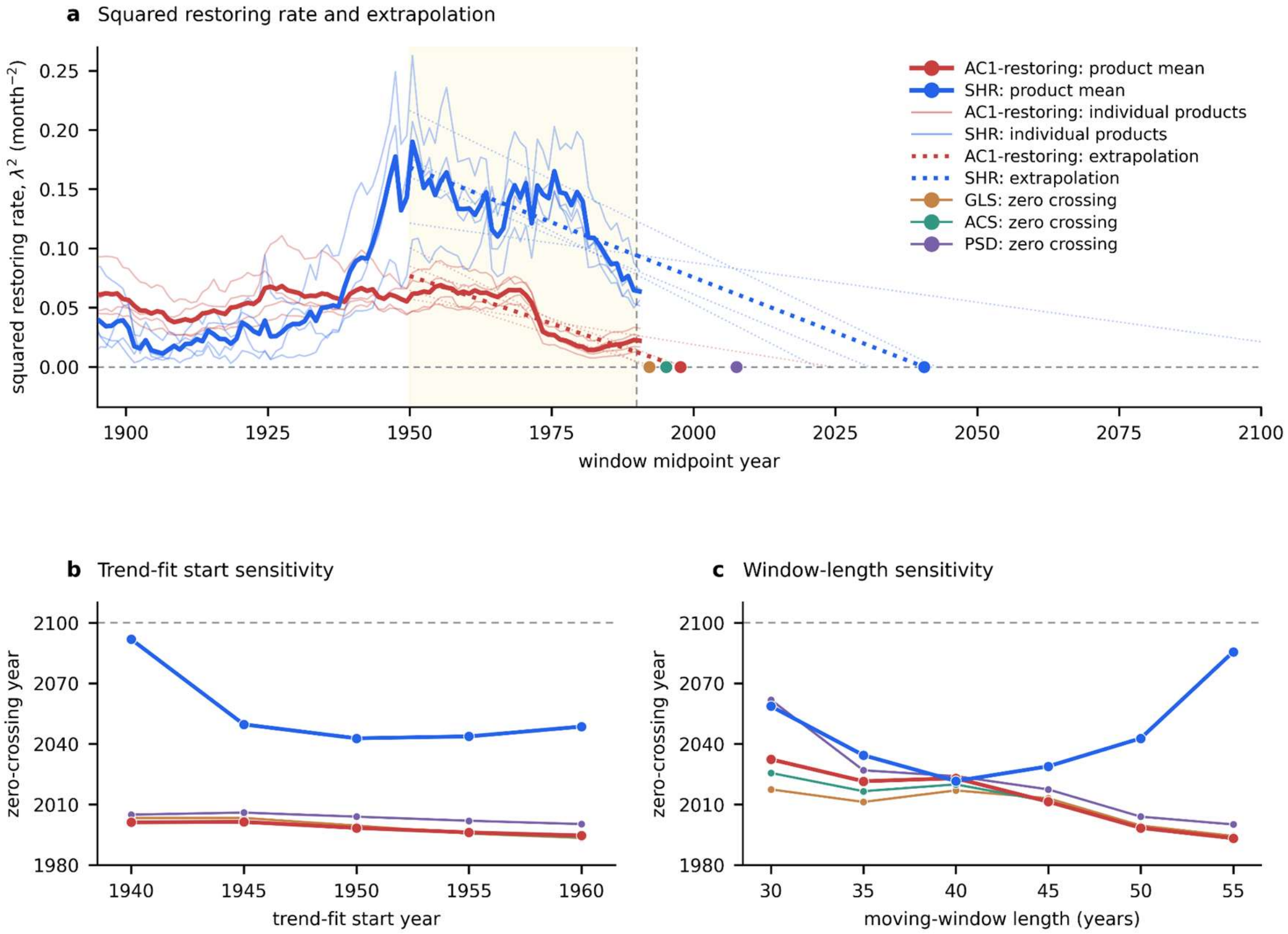

**Fig. 6 | SHR implies a later tipping time than AC1-restoring in observations. a,** Squared restoring rate ($\lambda^2$) of subpolar SST, calculated in 50-year moving windows using 20CRv3 surface heat flux paired with four SST products: HadISST, ERSSTv5, COBE-SST2 and Kaplan. Red denotes AC1-restoring, and blue denotes SHR. Dark curves show the mean of $\lambda^2$ across SST products, light curves show individual SST products, solid curves show moving-window estimates and dotted curves show linear extrapolations fitted over 1950–1990. Filled markers on the zero line show zero crossings of the product-mean fits for all five methods, including GLS (orange), ACS (green) and PSD (purple). Pale yellow shading marks the trend-fit interval. The vertical dashed line marks 1990, the midpoint of the final 1966–2015 window, and the horizontal dashed line marks $\lambda^2 = 0$. **b,** Zero-crossing year for HadISST paired with 20CRv3 as a function of trend-fit start year using 50-year moving windows. **c,** Zero-crossing year as a function of moving-window length using HadISST paired with 20CRv3 and trends fitted from 1950. In **b** and **c,** the zero-crossing year is the zero crossing of the corresponding linear fit of $\lambda^2$, and horizontal dashed lines mark 2100. These zero crossings quantify sensitivity to the estimator and fitting choices and are not forecasts of an SPG or AMOC transition.

## Discussion

This study shows that SST persistence does not uniquely diagnose declining SPG stability. Oceanic forcing timescale and temporal binning inflate SST persistence, causing AC1-restoring to underestimate both the restoring rate and its decline towards tipping, while changes in forcing alone can produce apparent declines in AC1-restoring. Recent methods that account for correlated noise remain substantially biased under mixed forcing and prone to forcing-driven false alarms, consistent with their assumption of a single noise process. SHR largely avoids these biases by estimating restoring from the SST response to atmospheric heat-flux forcing rather than from total SST autocorrelation. In idealized experiments, SHR captured the decline in restoring towards tipping without forcing-driven false alarms. In CMIP6 models and observations, AC1-restoring was systematically lower than SHR, and SHR implied a later tipping time than AC1-restoring in nearly all observational configurations. These results provide a more physically constrained interpretation of SST early-warning signals but, given the large uncertainties in extrapolation methods and observational data, do not constitute a forecast of an SPG or AMOC transition.

Two ocean processes provide plausible physical origins for the oceanic forcing and restoring identified here. The first is lateral heat transport. Slowly evolving anomalies in heat-transport convergence, driven by anomalous geostrophic currents acting on strong mean temperature gradients and modulated by wind-driven and buoyancy-driven circulation changes, can sustain SST anomalies over several years.[37,44–46] Ocean heat transport convergence offsets heat loss to the atmosphere and maintains positive anomalies, whereas divergence maintains negative ones.[26,47] The second is deep winter mixing, which affects SST in two opposing ways. Anomalies stored beneath the shallow summer mixed layer re-emerge when the mixed layer deepens in winter, acting as oceanic forcing,[28] whereas vertical mixing over the deep winter mixed layer damps SST anomalies and contributes to $\lambda_o$.[27] In CESM2, where convection and vertical mixing are parameterized, this damping is likely to form a large part of the dominant residual term (Fig. 5c). Because the location and extent of deep convection differ among climate models,[3,40] a fixed regional estimate may also sample convective conditions differently, which may contribute to the spread of $\lambda_{SHR}$ across models (Fig. 4a). Even when estimated accurately, SST restoring therefore characterizes regional, ocean-dominated SST recovery rather than the stability of the full SPG or AMOC circulation.

The main limitations of SHR arise from its model assumptions and data requirements. SHR builds on the local stochastic climate model, in which SST anomalies are driven by short-lived atmospheric forcing and damped by air–sea and ocean processes.[22,23,38] First, remote SST anomalies can sustain atmospheric anomalies over the subpolar North Atlantic through teleconnections and nonlocal feedbacks,[30,48] making atmospheric forcing more persistent than assumed. Second, atmospheric and oceanic forcing, commonly treated as independent,[22–25,36] may be partly coupled, because the subpolar ocean circulation responds to atmospheric forcing, such as the North Atlantic Oscillation, on timescales from months to decades,[46,49] and deep winter mixing can respond even faster. Strong surface heat loss, for example during cold-air outbreaks or the positive phase of the North Atlantic Oscillation, cools and densifies surface water and deepens the mixed layer within weeks. This deepening entrains subsurface water of different temperatures and increases the heat capacity of the mixed layer, both of which alter SST and hence the subsequent surface heat flux.[27] Oceanic responses within the 1–2-month lags used by SHR could bias its estimates, but slower responses would not. In addition, SHR depends on the lag choice, record length and surface heat-flux data. In idealized experiments, SHR estimates were close to unbiased on average, but their uncertainty increased when longer lags were used, and their relative sampling uncertainty was only slightly larger than that of AC1-restoring and decreased with record length (Supplementary Fig. 1).

Observational and reanalysis data introduce further uncertainty. Higher-order statistics such as autocorrelation are sensitive to data gaps, infilling and preprocessing in SST reconstructions,[12,13] which we partly mitigated by using four SST products with different reconstruction methods. Reanalysis heat flux is more uncertain, because it is model-derived, sparsely constrained in the early record (Supplementary Fig. 6)[50] and depends on near-surface air temperature, wind, humidity, radiation and cloud cover, which are poorly observed for most of the twentieth century.[12,13] Its higher-order statistics, including its lagged covariance with SST, may therefore be unrealistic. Two results nevertheless suggest that our main conclusion is relatively insensitive to reanalysis heat flux. In CMIP6 models, in which SST and heat flux are dynamically consistent, AC1-restoring was also systematically lower than SHR (Fig. 4a), and in observations this contrast held across all four SST products since the mid-twentieth century (Fig. 6a). The CESM2 decomposition is further limited by archived offline output, which lacks the process-level tendencies needed to resolve the residual term. Online heat-budget diagnostics could separate the contributions of entrainment, convection, vertical mixing and parameterized transport to SST restoring.

Beyond subpolar SST, our results indicate that the reliability of a resilience indicator depends on whether its statistical assumptions match the physical processes that drive the system. SHR performs better than persistence-based methods because its assumptions about the forcing are explicit and physically motivated. Other tipping elements, such as tropical forests, ice sheets and monsoon systems, are driven by forcings with different sources and timescales,[5,14] and vegetation resilience estimates likewise depend on system properties.[20] Designing indicators from a physical understanding of the forcing, rather than assuming white or single red noise,[19] may therefore improve early-warning signals more generally. For the SPG, future work should identify the mechanisms behind red oceanic forcing and oceanic restoring, test whether declines in SHR accompany changes in deep convection, SPG strength or AMOC transport, and develop a probabilistic framework that propagates observational and methodological uncertainty instead of relying on a single implied tipping time.

## Methods

**Linear stochastic climate model.** We used a linear stochastic model to assess how temporal binning and oceanic forcing alter the relationship between SST persistence and the prescribed restoring rate[23,24]. The SST anomaly $T$ evolves as

$$\frac{dT}{dt} = H(t) + O(t) \equiv -\lambda T(t) + F_a(t) + F_o(t) \tag{M1}$$

Here $H$ is the net surface heat flux and $O$ is the ocean heat transport convergence, which includes advection and diffusive processes such as vertical mixing and entrainment.[26] Both are expressed as SST tendencies:

$$H(t) = -\lambda_a T(t) + F_a(t) \tag{M2}$$

$$O(t) = -\lambda_o T(t) + F_o(t) \tag{M3}$$

The $\lambda_a$ and $\lambda_o$ are the atmospheric and oceanic contributions to the restoring rate $\lambda = \lambda_a + \lambda_o$. Atmospheric forcing, $F_a$, represents synoptic weather variability and is approximated as white noise $F_a(t) = \sigma_a \xi_a(t)$.[22] Oceanic forcing, $F_o$, represents slow subsurface, mixing, circulation processes, modelled as a red-noise process with decay rate $a$,[24]

$$\frac{dF_o}{dt} = -aF_o + \sigma_o \xi_o(t). \tag{M4}$$

where $\xi_a$ and $\xi_o$ are independent Gaussian white noise with unit variance. The white noise $\xi_o$ represents faster oceanic processes, such as convection, mixing, entrainment and small-scale eddies.[24,25] For unbinned SST, the analytical solution of autocovariance is

$$C_{TT}(\tau) = \frac{\sigma_a^2}{2\lambda} e^{-\lambda|\tau|} + \frac{\sigma_o^2}{2a\lambda(\lambda^2 - a^2)} \left[ \lambda e^{-a|\tau|} - a e^{-\lambda|\tau|} \right] \tag{M5}$$

The second term introduces a second decay timescale $1/\mathrm{a}$, so SST persistence depends on both restoring and oceanic forcing timescale. Temporal binning over a window of length $L$ is defined by the centred running mean[24,30]

$$\bar{T}(t) = \frac{1}{L} \int_{-L/2}^{L/2} T(t + \nu)\, \mathrm{d}\nu \tag{M6}$$

Here, non-overlapping bins correspond to this running mean evaluated at bin midpoints separated by L, so its covariance also describes binned data at lags $\tau = 0, L, 2L, \ldots.$. The covariance of the binned series can be derived as

$$\begin{aligned} C_{\overline{TT}}(\tau) &= \frac{\sigma_o^2}{2a^3(\lambda^2 - a^2)L^2} \left[ e^{-a|\tau - L|} + e^{-a|\tau + L|} - 2e^{-a|\tau|} + 2a\, max(L - |\tau|, 0) \right] \\ &+ \frac{1}{2\lambda^3 L^2} \left( \sigma_a^2 - \frac{\sigma_o^2}{\lambda^2 - a^2} \right) \left[ e^{-\lambda|\tau - L|} + e^{-\lambda|\tau + L|} - 2e^{-\lambda|\tau|} + 2\lambda\, max(L - |\tau|, 0) \right] \end{aligned} \tag{M7}$$

Autocorrelations were obtained by normalizing each covariance by its zero-lag value,

$$\rho_T(\tau) = \frac{C_{TT}(\tau)}{C_{TT}(0)}, \qquad \rho_{\bar{T}}(\tau) = \frac{C_{\overline{TT}}(\tau)}{C_{\overline{TT}}(0)} \tag{M8}$$

For Fig. 1, $\lambda$ was fixed at $0.5\ \mathrm{month}^{-1}$, with $\lambda_a = 0.42\ \mathrm{month}^{-1}$ and $\lambda_o = 0.08\ \mathrm{month}^{-1}$. Time was expressed in months and SST in normalized units. The atmospheric noise amplitude was $\sigma_a = 1$, and the oceanic forcing amplitude was $\sigma_o = 0.25$ for MIXED and MIXED+BIN and zero for WHITE and BIN. The oceanic forcing decay rate was $a = 0.12\ \mathrm{month}^{-1}$. In Fig. 1a, WHITE and MIXED use the unbinned autocorrelation, whereas BIN and MIXED+BIN use the binned autocorrelation with $L = 1$ month.

**SST-heat-flux restoring estimator (SHR).** SHR estimates the restoring rate from the decay of the lagged covariance between atmospheric forcing and subsequent SST. Because atmospheric forcing is not directly observed, it is reconstructed from the surface heat flux using equation (M2),

$$F_a(t) = H(t) + \lambda_a T(t) \tag{M9}$$

where $\lambda_a$ is estimated from the lagged covariance between SST and subsequent heat flux (see Parameter estimation). We define $C_{TF_a}(\tau) = Cov[F_a(t), T(t + \tau)]$, with overbars denoting binned series as in equation (M6), so that positive τ means that $F_a$ leads $T$. The unbinned and binned covariances are

$$C_{TF_a}(\tau) = \begin{cases} 0, & \tau < 0 \\ \dfrac{\sigma_a^2}{2}, & \tau = 0 \\ \sigma_a^2 \, e^{-\lambda\tau}, & \tau > 0 \end{cases}, \quad C_{\bar{T}\overline{F_a}}(\tau) = \begin{cases} 0, & \tau \leq -\mathrm{L}, \\ \dfrac{\sigma_a^2}{L^2}\left[\dfrac{L}{\lambda} + \dfrac{1}{\lambda^2}\left(e^{-\lambda L} - 1\right)\right], & \tau = 0, \\ A(L)e^{-\lambda\tau}, & \tau \geq \mathrm{L}. \end{cases} \tag{M10}$$

where $A(L) = \frac{\sigma_a^2}{L^2\lambda^2} e^{-\lambda \mathrm{L}}\left(e^{\lambda L} - 1\right)^2$. Binned covariances are needed only at lags $\tau = kL$, where k is an integer. For $0 < |\tau| < L$, the running means overlap and the covariance takes a different form, which is not required here. For positive lags, the unbinned and binned covariances are both proportional to $e^{-\lambda\tau}$ and differ only in amplitude. The restoring rate is therefore estimated from the ratio of covariances at two short lags,

$$\lambda_{SHR} = -\frac{1}{\Delta\tau} \ln\left[\frac{C_{\bar{T}\overline{F_a}}(2\Delta\tau)}{C_{\bar{T}\overline{F_a}}(\Delta\tau)}\right] \tag{M11}$$

where $\Delta\tau = 1$ month, so that the covariances are evaluated at lags of 1 and 2 months. The ratio cancels the covariance amplitude, $A(L)$, including the binning factor, and retains the $\lambda$.

**Comparison methods.** We compared SHR with four published methods that estimate the restoring rate under temporally correlated forcing. We describe them briefly and refer to the original publications for details. The generalized least squares (GLS) method[6] regresses SST increments on SST with first-order autoregressive residuals. The regression coefficient $\beta$ gives the restoring rate as $\lambda_{GLS} = -ln(1 + \beta)/\Delta t$, because $1 + \beta$ approximates the lag-one autocorrelation when the residual autocorrelation is weak.[13] The autocorrelation-fitting (ACS) and spectrum-fitting (PSD) methods[19] fit a model of SST driven by a single red-noise process to the autocorrelation function at lags of 0–2 months and to the band-averaged log periodogram, respectively. Because the fit cannot distinguish the restoring rate from the forcing rate, the smaller fitted rate is taken as the restoring rate, following the original implementation. The ratio-of-spectra (ROSA) method[35] estimates the restoring rate from the ratio of the SST spectrum to the forcing spectrum and therefore requires the total forcing. As oceanic forcing is not observed, we supplied atmospheric forcing alone (Supplementary Fig. 2). All methods were applied to the same records and windows as SHR.

**Trend significance and bias.** For each of the 1,000 Monte Carlo realizations, we fitted a linear trend to the restoring-rate estimates across windows. To test whether a decline was significant, we generated null ensembles of 1,000 realizations in which restoring did not change, with the control parameter or forcing held at its initial value and the same model, binning, windows and estimators. These null trends give the distribution of trends expected under constant restoring. A decline was considered significant if its trend was more negative than 95% of the null trends for the same case and estimator. The percentage of realizations with a significant decline gives the detection rate in the fold experiment and the false-alarm rate in the fixed-restoring experiments. Because the null ensembles use the same overlapping windows and correlated forcing, this test accounts for their effects on trend significance. The trend bias is the percentage difference between the ensemble-mean estimated trend and the true trend, so that negative values indicate an underestimated decline.

**CMIP6 and observational data.** We analyzed monthly historical simulations from 31 CMIP6 models[51] over 1850–2014 (Supplementary Table 1). For each model, SST, net downward surface heat flux and mixed-layer depth were remapped to a common $1^\circ \times 1^\circ$ grid and averaged over the SPG, defined as $50^\circ\text{–}65^\circ\text{N}$ and $60^\circ\text{W–}0^\circ$. Multi-model means were calculated with equal weighting across models. For the comparison in Fig. 4, HadISST[52] was paired with net downward surface heat flux from 20CRv3 over 1940–2015[50], ERA5 over 1940–2024[53] and OAFlux over 1983–2009.[54] The implied tipping-time analysis in Fig. 6 used HadISST, NOAA ERSSTv5,[55] COBE-SST2[56] and Kaplan SST,[57] each paired with 20CRv3 over 1870–2015. Observational mixed-layer depth was taken from the GOSML climatology.[58] All model and observational records were deseasonalized and linearly detrended within each estimation window. ENSO variability was also removed when estimating $\lambda_a$.[25]

## Parameter estimation

All heat-flux terms were expressed as SST tendencies before restoring was estimated. The net downward surface heat flux $\widetilde{H}$ ($W\ m^{-2}$) was converted to the dimension of temperature tendency (ºC/s),

$$H = \frac{\widetilde{H}}{\rho C_p h} \tag{M12}$$

where $\rho = 1{,}025\ \mathrm{kg\,m^{-3}}$ is the seawater density, $C_p = 3{,}990\ \mathrm{J\,kg^{-1}\,K^{-1}}$ is the specific heat capacity of seawater, and $h$ is the mixed-layer depth. We used the regional mixed-layer depth of each CMIP6 model and, for observations, the GOSML climatological SPG mean of 99 m.

With the lagged covariance defined as $C_{XY}(\tau) = \mathrm{Cov}[X(t), Y(t+\tau)]$. The local atmospheric restoring was estimated using the equilibrium feedback analysis (EFA), [30,48]

$$\lambda_a = -\frac{1}{\rho C_p h}\left(\frac{C_{T\widetilde{H}}(\Delta\tau)}{C_{TT}(\Delta\tau)}\right), \qquad \Delta\tau = 1\ month \tag{M13}$$

The atmospheric forcing was then reconstructed using equation (M9), and its magnitude was quantified by $\mathrm{Var}(F_a)$. The oceanic forcing was obtained from the SST tendency equation after removing the atmospheric heat-flux tendency and the oceanic damping term,

$$F_o(t) = \frac{dT(t)}{dt} + \lambda_o T(t) - H(t) \tag{M14}$$

where $\lambda_o = \lambda_{SHR} - \lambda_a$. The SST tendency $dT/dt$ was estimated from monthly SST anomalies using a centered finite difference. The decay rate of the oceanic forcing was estimated from the autocovariance of $F_o$,

$$a = -\frac{1}{\Delta\tau}\ln\left[\frac{C_{F_oF_o}(2\Delta\tau)}{C_{F_oF_o}(\Delta\tau)}\right] \tag{M15}$$

giving the oceanic forcing timescale $1/a$. The relative magnitude of oceanic forcing was quantified as

$$R_F = \frac{\mathrm{Var}(F_o)}{\mathrm{Var}(F_a)} \tag{M16}$$

The oceanic forcing timescale and $R_F$ were used to position the CMIP6 models and observations in Fig. 4b. The theoretical underestimate shown in the background was calculated from equations (M5)–(M8) with $L = 1$ month, at the CMIP6 multi-model mean $\lambda_{SHR}$.

**Restoring-rate decomposition in CESM2.** We used CESM2 as a process-oriented case study to decompose the SHR restoring rate into atmospheric and oceanic contributions, $\lambda_{SHR} = \lambda_a + \lambda_o$. The analysis compared the subpolar region (50°–65°N, 60°W–0°) with a midlatitude North Atlantic region (35°–50°N, 60°–20°W). The net downward surface heat flux was separated into latent-heat, sensible-heat, longwave and shortwave components,

$$\widetilde{H} = \widetilde{H}_{\mathrm{LH}} + \widetilde{H}_{\mathrm{SH}} + \widetilde{H}_{\mathrm{LW}} + \widetilde{H}_{\mathrm{SW}} \tag{M17}$$

The raw restoring contribution of each component was estimated from its lagged covariance with SST, as in equation (M13),

$$\lambda_X^{\mathrm{raw}} = -\frac{s_m}{\rho C_p h} \frac{C_{T\widetilde{H}_X}(\Delta\tau)}{C_{TT}(\Delta\tau)}, \quad X \in \{LH, SH, LW, SW\} \tag{M18}$$

where $s_m = 2.6298 \times 10^6$ second per month. The total ocean heat-budget tendency was calculated as the residual of the mixed-layer temperature budget [59],

$$Q_o = \rho C_p h \frac{\partial T}{\partial t} - \widetilde{H} \tag{M19}$$

and decomposed into resolved horizontal advection, resolved vertical advection and a residual term,

$$Q_o = Q_{\mathrm{adv,H}} + Q_{\mathrm{adv,V}} + Q_{\mathrm{res}} \tag{M20}$$

where

$$Q_{\mathrm{adv,H}} = -\rho C_p \int_{-h}^{0} \left( u \frac{\partial \Theta}{\partial x} + v \frac{\partial \Theta}{\partial y} \right) \mathrm{d}z, \qquad Q_{\mathrm{adv,V}} = -\rho C_p \int_{-h}^{0} w \frac{\partial \Theta}{\partial z} \, \mathrm{d}z, \tag{M21}$$

with $\Theta$ the three-dimensional ocean temperature field and$u$, $v$ and $w$ are the velocity components. The residual term, $Q_{\mathrm{res}} = Q_o - Q_{\mathrm{adv,H}} - Q_{\mathrm{adv,V}}$, includes entrainment, parameterized vertical mixing and convection, diffusion and numerical closure. Each ocean term was converted to a raw restoring contribution using equation (M18), with $\widetilde{H}_X$ replaced by the corresponding $Q_Y$. The atmospheric and ocean subcomponents were then rescaled separately,

$$\lambda_X = \lambda_a \frac{\lambda_X^{\mathrm{raw}}}{\sum_j \lambda_j^{\mathrm{raw}}}, \qquad \lambda_Y = \lambda_o \frac{\lambda_Y^{\mathrm{raw}}}{\sum_k \lambda_k^{\mathrm{raw}}}, \tag{M22}$$

where $j$ denotes the four atmospheric components and $k$ denotes the three ocean components. This rescaling preserves their relative covariance-based contributions while ensuring closure with $\lambda_{SHR}$.

# Supplementary figures

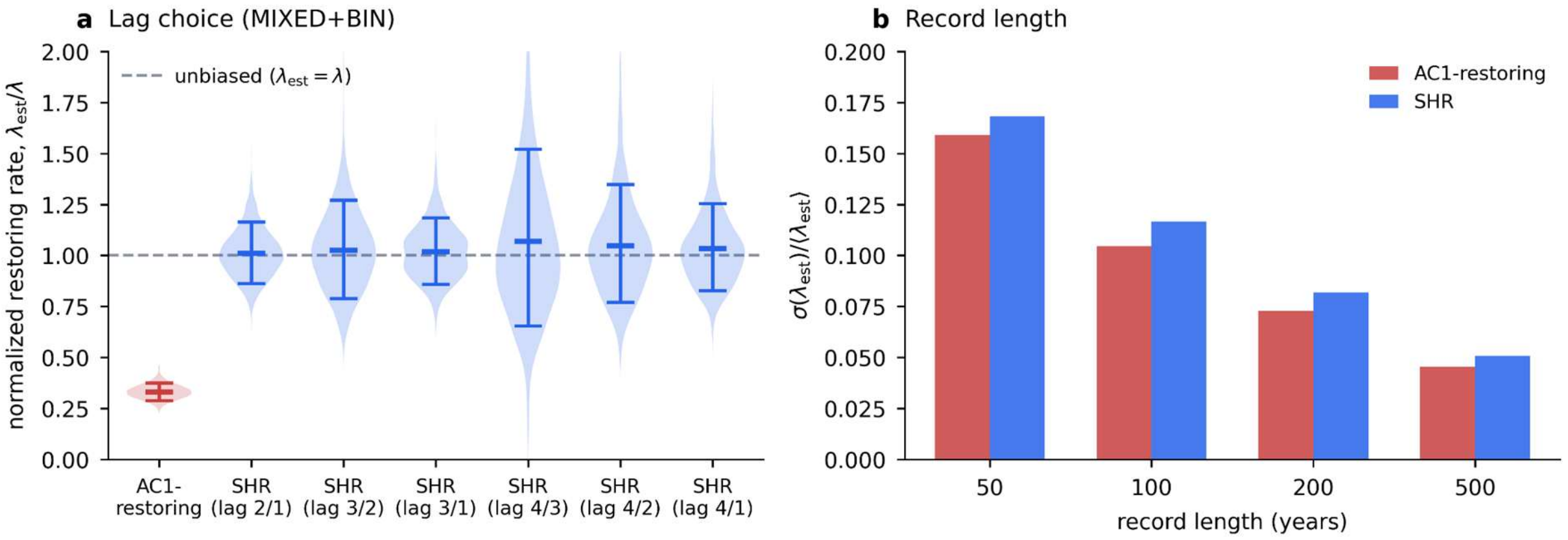

**Supplementary Fig. 1 | SHR is robust to covariance-lag choice but has slightly greater finite-sample uncertainty. a,** Normalized restoring estimates from 1,000 independent realizations of the combined synthetic benchmark in Fig. 1d, with one-month temporal binning, an oceanic forcing memory timescale of $a^{-1} \approx 8.3$ months and a prescribed restoring rate of $\lambda = 0.5\ \text{month}^{-1}$. AC1-restoring is biased low, whereas SHR estimates using covariance-lag pairs 2/1 to 4/1 remain centered near the prescribed rate. The lag pairs denote the numerator and denominator covariance lags in months. Violins show the distributions for 100-year records. Vertical lines span the 10th–90th percentiles, long horizontal ticks mark medians and shorter ticks mark the 25th and 75th percentiles. b, Relative finite-sample uncertainty, quantified as $\sigma(\lambda_{est})/\langle\lambda_{est}\rangle$, for AC1-restoring and SHR using covariance lags 2/1 across record lengths of 50–500 years. SHR has slightly greater sampling uncertainty, particularly for short records, but avoids the structural underestimation shown in **a**.

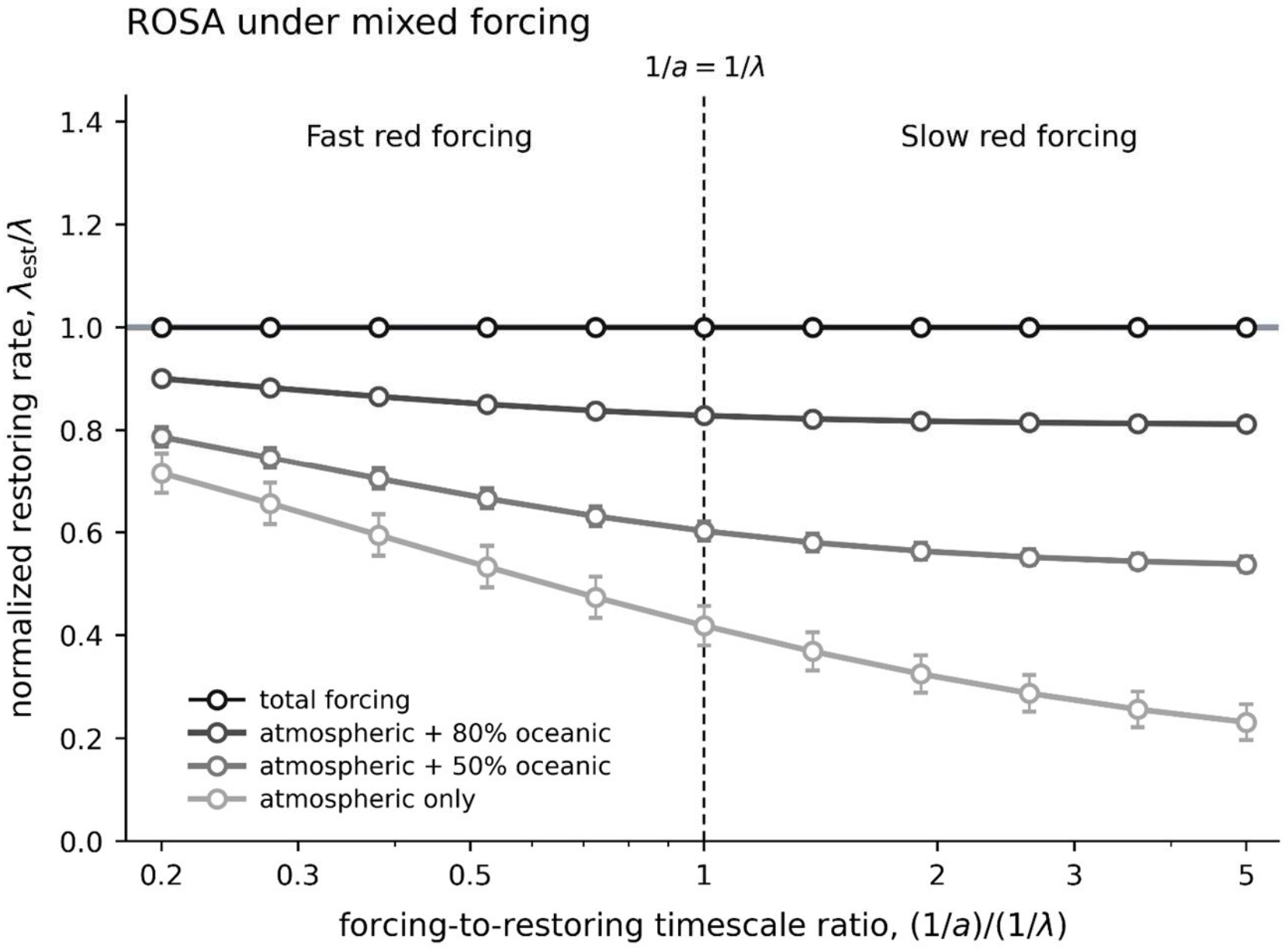

**Supplementary Fig. 2 | ROSA underestimates the restoring rate when the supplied forcing is incomplete.** Normalized restoring estimates from ROSA[35], $\lambda_{est}/\lambda$, as a function of the forcing-to-restoring timescale ratio, $(1/a)/(1/\lambda)$, under mixed forcing. The forcing supplied to ROSA is the total forcing, the atmospheric forcing plus 80% or 50% of the oceanic forcing amplitude, or the atmospheric forcing only. With the total forcing, the estimate coincides with the prescribed restoring rate (grey horizontal line, $\lambda = 0.5$ $month^{-1}$). All experiments use 200-year records. Symbols show the mean and error bars ±1 standard deviation across 1000 Monte Carlo realizations. The dashed vertical line indicates equal forcing and restoring timescales.

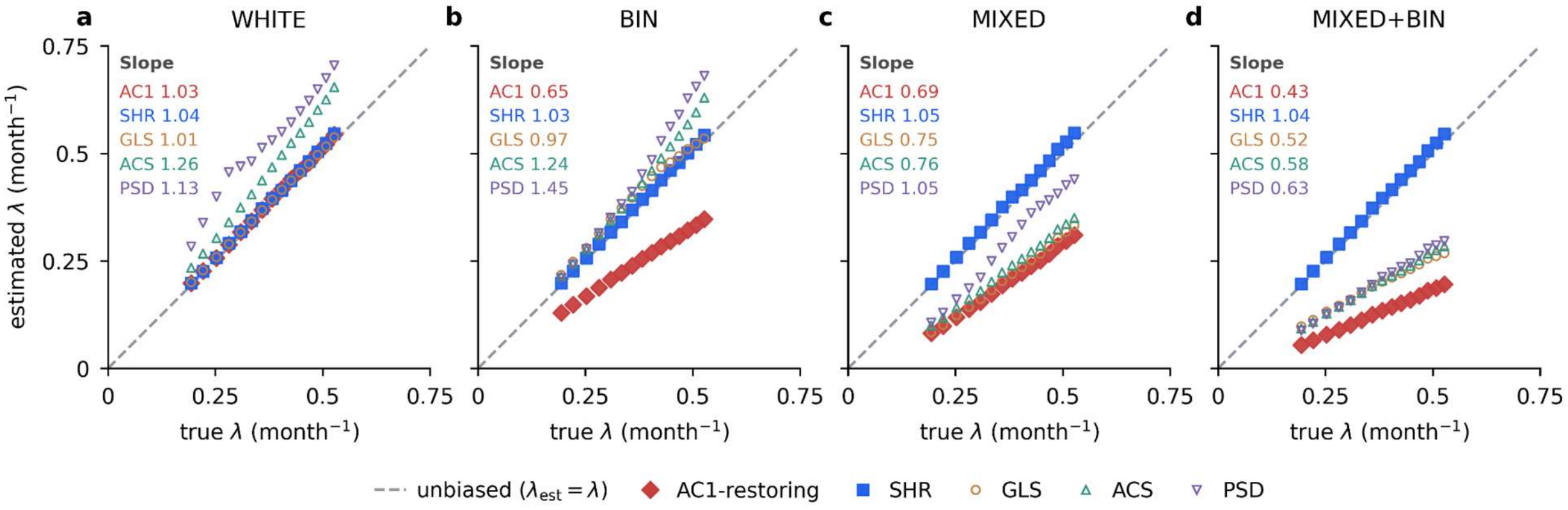

**Supplementary Fig. 3 | Estimated versus true restoring rate in the fold-model experiments.** As in Fig. 3b–e, but showing the ensemble-mean estimated restoring rate against the true restoring rate $\lambda$ for all five methods. The dashed line marks unbiased estimates. Values give the slopes of linear fits.

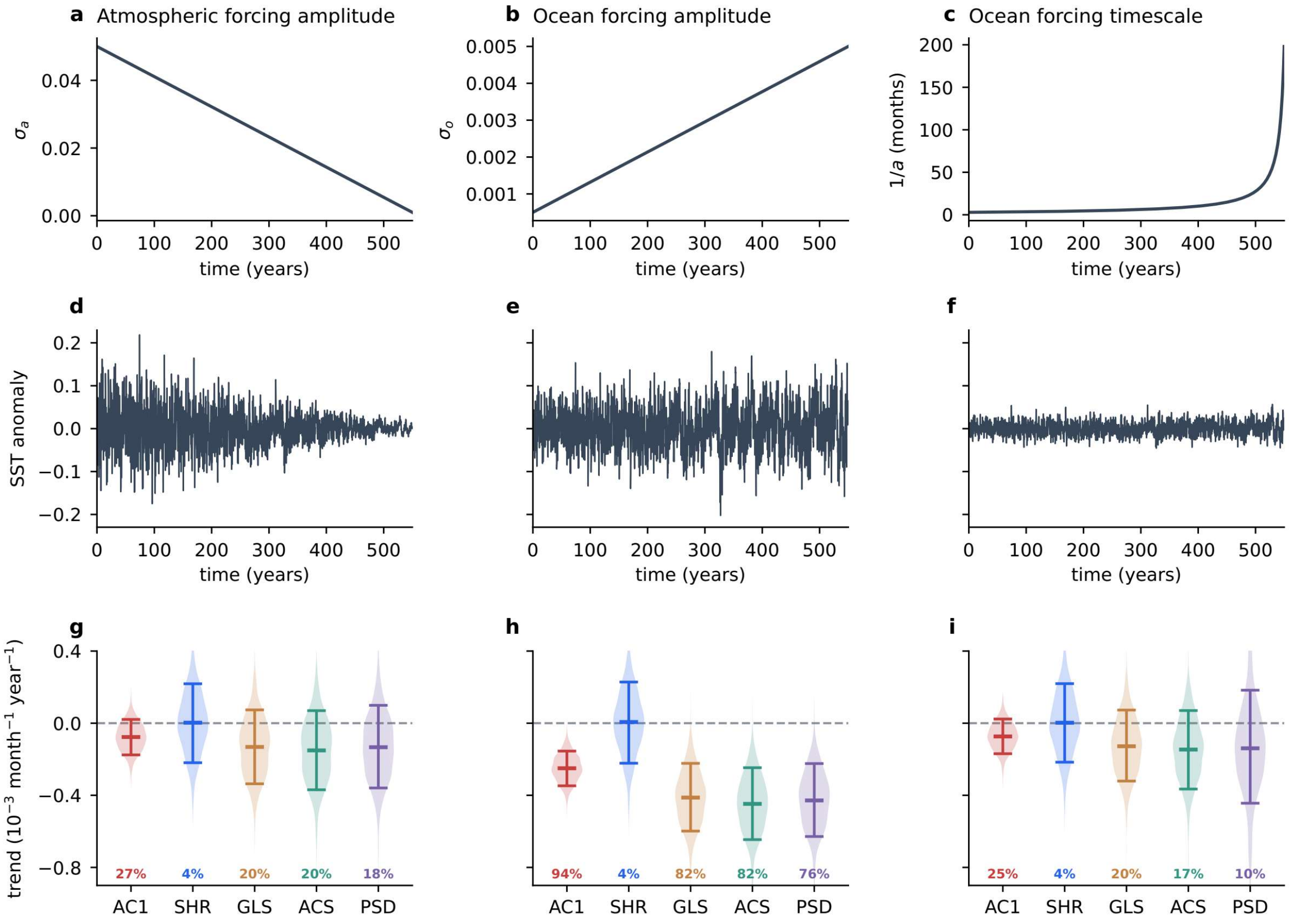

**Supplementary Fig. 4 | False-alarm test under changing forcing with constant restoring.** SST is simulated with a linear stochastic model, $dT/dt = -\lambda T + F_{atm} + F_{ocn}$, with a constant restoring rate $\lambda = 0.30$ month$^{-1}$. The oceanic forcing $F_{ocn}$ is a red-noise process with decorrelation timescale $1/a$. In each experiment, one forcing property changes over time while the others are held constant. **a–c,** Prescribed changes in the atmospheric forcing amplitude $\sigma_a$ **(a)**, the oceanic forcing amplitude $\sigma_o$ **(b)** and the oceanic forcing timescale $1/a$ **(c)**. **d–f,** Monthly-mean SST anomalies from a single realization of each experiment. **g–i,** Distributions of restoring-rate trends estimated in 50-year sliding windows between years 2.5 and 402.5. The dashed line marks the true trend of zero. Vertical bars denote the 10th–90th percentile range and horizontal bars represent the ensemble mean. Colored values give the false-alarm rate (Methods). Simulations use a time step of 0.05 months over 550 years. Ensemble statistics in **g–i** are based on 1,000 Monte Carlo realizations for each experiment.

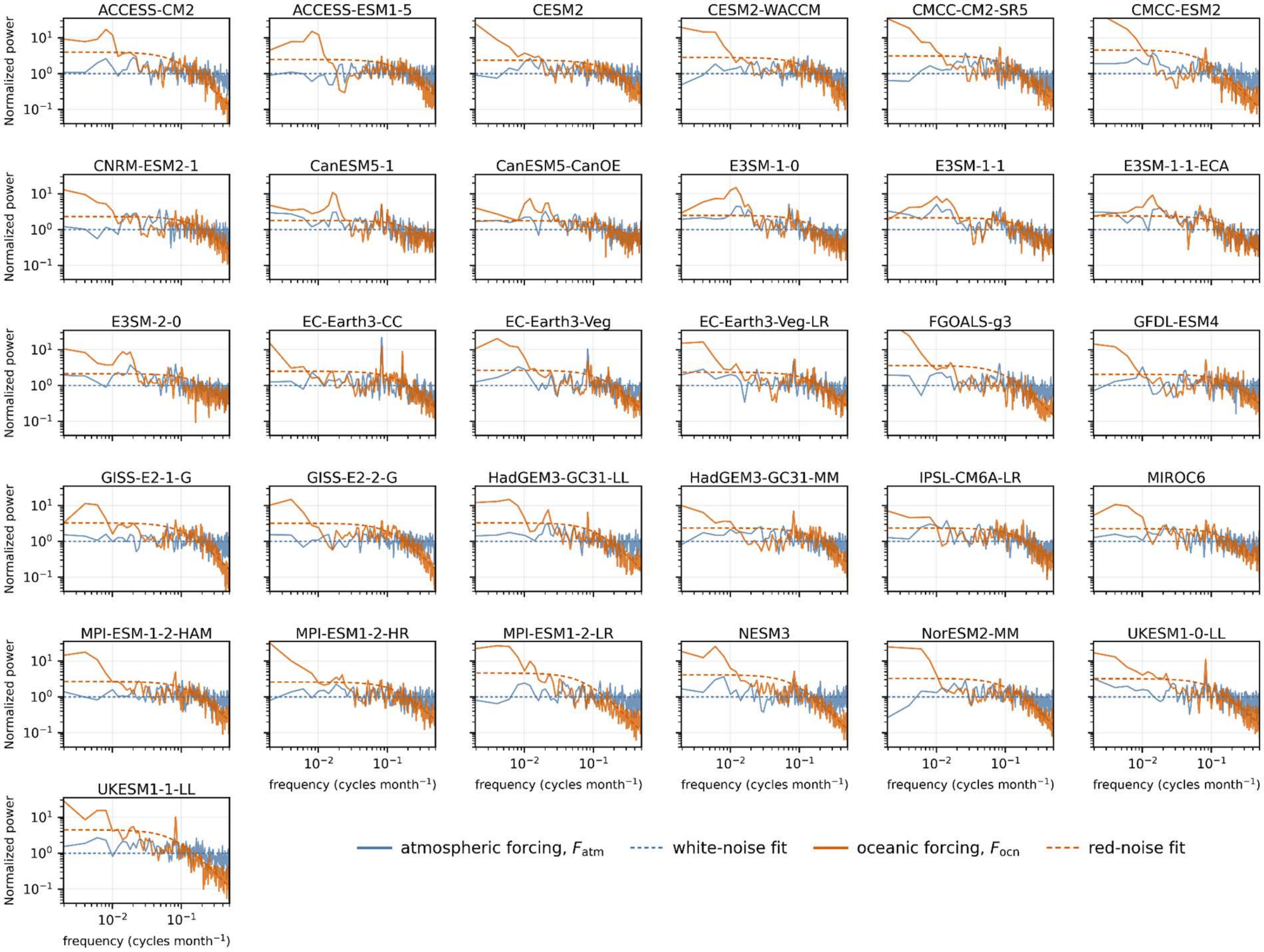

**Supplementary Fig. 5 | Spectrum of atmospheric and oceanic forcing of subpolar North Atlantic SST in CMIP6 models.** Each panel shows one of the 31 CMIP6 models analyzed in Fig. 4. Blue and orange curves show the normalized Welch power spectrum of atmospheric heat-flux forcing, $F_{atm} = H + \lambda_{atm}T$, and oceanic forcing, $F_{ocn} = \mathrm{d}T/\mathrm{d}t - H + \lambda_{ocn}T$, respectively. Dashed lines show the white-noise fits to $F_{atm}$ (blue) and red-noise fits to $F_{ocn}$ (orange). Spectrum are normalized by each component’s mean power.

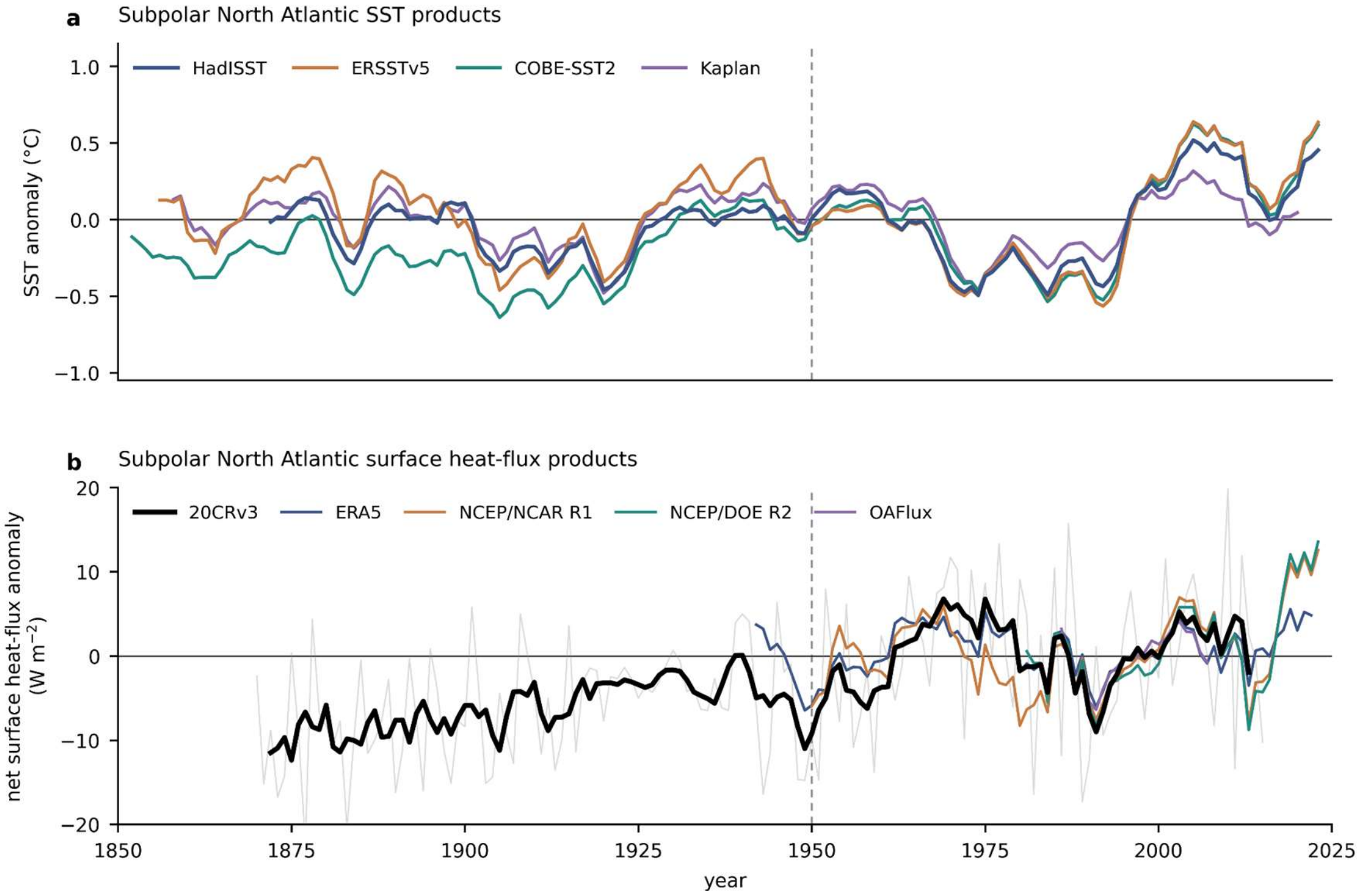

**Supplementary Fig. 6 | Observations of subpolar North Atlantic SST and surface heat flux. a,** SST anomalies averaged over 50-65$^o$N, 60W-0$^o$ from HadISST, ERSSTv5, COBE-SST2 and Kaplan SST, the four SST products used in Fig. 6. **b,** Net downward surface heat flux anomalies from 20CRv3, ERA5, NCEP/NCAR R1, NCEP/DOE R2 and OAFlux over the same region, with positive values directed into the ocean. Thick lines show five-year running means of annual anomalies, relative to each product’s 1981–2010 monthly climatology. The thin grey line in b shows annual 20CRv3 values. Dashed lines mark 1950, the start of the trend fits in Fig. 6.

**Supplementary Table 1 | CMIP6 models included in the historical analysis.** The 31 models used in Fig. 4 are listed below. Monthly SST, net downward surface heat flux and mixed-layer depth were analyzed over 1850-2014 in the SPG (50°-65° N, 60° W-0°).

| No. | CMIP6 model |
| --- | --- |
| 1 | ACCESS-CM2 |
| 2 | ACCESS-ESM1-5 |
| 3 | CanESM5-1 |
| 4 | CanESM5-CanOE |
| 5 | CESM2 |
| 6 | CESM2-WACCM |
| 7 | CMCC-CM2-SR5 |
| 8 | CMCC-ESM2 |
| 9 | CNRM-ESM2-1 |
| 10 | E3SM-1-0 |
| 11 | E3SM-1-1 |
| 12 | E3SM-1-1-ECA |
| 13 | E3SM-2-0 |
| 14 | EC-Earth3-CC |
| 15 | EC-Earth3-Veg |
| 16 | EC-Earth3-Veg-LR |
| 17 | FGOALS-g3 |
| 18 | GFDL-ESM4 |
| 19 | GISS-E2-1-G |
| 20 | GISS-E2-2-G |
| 21 | HadGEM3-GC31-LL |
| 22 | HadGEM3-GC31-MM |
| 23 | IPSL-CM6A-LR |
| 24 | MIROC6 |
| 25 | MPI-ESM-1-2-HAM |
| 26 | MPI-ESM1-2-HR |
| 27 | MPI-ESM1-2-LR |
| 28 | NESM3 |
| 29 | NorESM2-MM |
| 30 | UKESM1-0-LL |
| 31 | UKESM1-1-LL |

**Data availability** All data used are publicly available online, as described in detail in the dataset section of Methods.

**Code availability** Codes for the production of the figures are available from the corresponding author upon request.

**Acknowledgements** We acknowledge the CMIP6 model data downloading and processing support from Edinburgh International Data Facility (EIDF). This work is funded by the Advanced Research + Invention Agency (ARIA).

**Author Contributions** Conceptualization: P.G., Methodology: P.G., Investigation: P.G., V.E., Visualization: P.G. Writing: P.G., V.E.

**Competing Interests** The authors declare no competing interests.